\documentclass[a4paper,twoside,12pt]{article}
\input{obsjkt.sty}

\newcommand{\Msun}{\ensuremath{~{\rm M}_\odot}}                   
\newcommand{\Rsun}{\ensuremath{~{\rm R}_\odot}}                   
\newcommand{\Lsun}{\ensuremath{~{\rm L}_\odot}}                   
\newcommand{\Teff}{\ensuremath{T_{\rm eff}}}                      
\newcommand{\TeffA}{\ensuremath{T_{\rm eff,A}}}                   
\newcommand{\TeffB}{\ensuremath{T_{\rm eff,B}}}                   
\newcommand{\FeH}{\ensuremath{\rm [Fe/H]}}                        
\newcommand{\logg}{\ensuremath{\log g}}                           
\newcommand{\degr}{\ensuremath{^\circ}}                           
\renewcommand{\kms}{~km~s$^{-1}$}                                 
\renewcommand{\cd}{~d$^{-1}$}                                     
\newcommand{\gaia}{\textit{Gaia}}                                 
\newcommand{\targ}{CW~CMa}

\usepackage{rotating}

\begin{document} 

\OBSheader{Rediscussion of eclipsing binaries: \targ}{J.\ Southworth}{2026 December}

\OBStitle{Rediscussion of eclipsing binaries. Paper 34. \\ The pulsating systems V575 Carinae and V681 Carinae in the PLATO southern field}

\OBSauth{John Southworth}

\OBSinstone{Astrophysics Group, Keele University, Staffordshire, ST5 5BG, UK}


\OBSabstract{We present an analysis of two multiple-star systems that show both eclipses and pulsations and are scheduled for observation with the forthcoming PLATO satellite for two years. V575~Car is a detached eclipsing binary with a period of 7.05~d and a slightly eccentric orbit. Using space-based light-curves and spectroscopic orbital parameters we determine approximate properties of the component stars (masses of 1.43 and 1.20\Msun\ and radii of 1.50 and 1.06\Rsun) and measure three pulsation frequencies (0.468, 0.532 and 0.665\cd). It is a promising candidate for detailed analysis of a $\gamma$~Dor pulsator whose mass and radius can be determined to high precision. V681~Car is an earlier-type system with shallow eclipses, $\delta$~Scuti pulsations, a circular orbit, and a 1.22~d orbital period. A large amount of third light is needed to fit the light-curve: the fractional light contributions are 72\% for the third star, and 16\% and 12\% for the components of the eclipsing binary. We measure 14 pulsation frequencies ranging from 0.99 to 18.51\cd, and attribute these to the bright, non-eclipsing component. The eclipsing stars have properties close to those of the Sun. V681~Car is not a promising object for further study due to the complications brought by the presence of the bright pulsating companion star.}


\section*{Introduction}

Detached eclipsing binary star systems (DEBs) are of fundamental importance to stellar astrophysics because they are the only stars whose masses and radii are measurable to high precision (as good as 0.2\% in the best cases; see ref.~\citenum{Maxted+20mn}). They are vital for understanding the evolution of stars and for calibrating theoretical evolutionary models \cite{Andersen91aarv,Torres++10aarv,HiglWeiss17aa,ClaretTorres18apj,Tkachenko+20aa}.

Asteroseismology provides a complementary method for determining the physical properties of stars \cite{Aerts++10book}. Pulsation frequencies are affected by stellar density, age, rotational profile and chemical mixing, so can be used to explore these properties in samples of stars \cite{Aerts+03sci,Briquet+07mn,Garcia+13aa,Bedding+20nat}.

The combination of pulsations and eclipses shows great promise in combining the advantages of DEBs and asteroseismology \cite{MeBowman26araa}. Many objects showing both eclipses and pulsations are now known, including solar-like oscillating giants \cite{Hekker+10apj,Gaulme+16apj,Thomsen+25aa}, $\gamma$~Doradus stars \cite{Debosscher+13aa,MeVanreeth22mn}, $\delta$~Scuti stars \cite{GaulmeGuzik19aa,Chen+22apjs,Jennings+24mn2}, slowly-pulsating B-stars \cite{Clausen96aa,MeBowman22mn}, $\beta$~Cephei stars \cite{Me+20mn,Me++21mn,EzeHandler24apjs}, and stochastic low-frequency pulsators \cite{Tkachenko+14mn,Me23obs6}.

The study of pulsating stars in DEBs requires extensive photometry, both to obtain a high frequency resolution and to determine the radii of the stars in the presence of pulsational signatures in the light-curve. The forthcoming PLATO space mission \cite{Rauer+25exa} is due to observe thousands of DEBs, including those containing pulsators. It will observe the LOPS2 (the second Long-duration Observation Phase Southern) field \cite{Nascimbeni+25aa} continuously for two years, and may continue for two further years. In the current work we explore two DEBs that show pulsations in their light-curves and have been selected for observation for the full two years in the LOPS2 field via the scvPIC process \cite{Zwintz+26exa}: V575~Car and V681~Car. Useful information on these two objects is given in Table~\ref{tab:info}.

\begin{table}[t]
\caption{\itshape  Basic information on V575~Car and V681~Car. The $BV$ magnitudes are each the mean of 158 (V575~Car) and 
153 (V681~Car) individual measurements \cite{Hog+00aa} distributed approximately randomly in orbital phase. \label{tab:info}}
\centering
\setlength{\tabcolsep}{3pt}
\begin{tabular}{@{}llll}
Property                         & V575 Car            & V681 Car              & Ref.                                 \\[3pt]
Right ascension (J2000)          & 07 24 49.58         & 07 39 03.74           & $\!$\citenum{Gaia23aa}               \\
Declination (J2000)              & $-$51 28 26.6       & $-$60 37 08.5         & $\!$\citenum{Gaia23aa}               \\
Henry Draper designation         & HD 58872            &                       & $\!$\citenum{CannonPickering19anhar} \\
\textit{Tycho} designation       & TYC 8132-1924-1     & TYC 8910-1677-1       & $\!$\citenum{Hog+00aa}               \\
\textit{Gaia} DR3 designation    & 5493620139204795904 & 5292428306097203328   & $\!$\citenum{Gaia23aa}               \\
\textit{Gaia} DR3 parallax (mas) & $9.0942 \pm 0.0179$ & $1.4249 \pm 0.2674$   & $\!$\citenum{Gaia23aa}               \\          
TESS\ Input Catalog name         & TIC 291466214       & TIC 350030939         & $\!$\citenum{Stassun+19aj}           \\          
$B$ magnitude                    & $8.19  \pm 0.01$    & $10.54 \pm 0.04$      & $\!$\citenum{Hog+00aa}               \\          
$V$ magnitude                    & $7.83  \pm 0.01$    & $9.96  \pm 0.03$      & $\!$\citenum{Hog+00aa}               \\          
$J$ magnitude                    & $7.116 \pm 0.023$   & $9.008 \pm 0.027$     & $\!$\citenum{Cutri+03book}           \\
$H$ magnitude                    & $6.982 \pm 0.027$   & $8.853 \pm 0.024$     & $\!$\citenum{Cutri+03book}           \\
$K_s$ magnitude                  & $6.917 \pm 0.024$   & $8.716 \pm 0.023$     & $\!$\citenum{Cutri+03book}           \\
Spectral type                    & F1\,V + F5\,V       & F0\,V + F6\,V + F8\,V & This work                            \\[3pt]       
\end{tabular}
\end{table}


\section*{V575 Carinae}

Strohmeier, Knigge \& Ott \cite{Strohmeier++65ibvs3} announced the discovery of variability in this star from the Bamberg sky patrol plates, labelling it BV 662. They gave an amplitude of 0.3~mag and spectral type of F8, but no indication of variability type. Otero \cite{Otero03ibvs} used archival light-curves to describe it as an EA variable with a period of 7.0508~d. On the basis of Otero's work, it was awarded the designation V575~Car by Kazarovets et al.\ \cite{Kazarovets+06ibvs}. It has since been included in catalogues of EBs observed during the TESS mission \cite{JustesenAlbrecht21apj,Prsa+22apjs} but we are not aware of a detailed study of this object. 

It was picked as one of a sample of well-detached EBs by Dr.\ Pierre Maxted for the 2024-25 final-year undergraduate astrophysics project at Keele University (module PHY-30006). The sample selection was made by extracting objects within the PLATO LOPS2 field, and with a morphology parameter below 0.6, from the TESS-EBs catalogue by Pr\v{s}a et al.\ \cite{Prsa+22apjs}. It was then identified by students as ``interesting'', and on visual inspection its TESS light-curve clearly shows both eclipses and $\gamma$~Dor pulsations.

No spectroscopic study of V575 Car has been published. However, a double-lined spectroscopic orbit is available from the \gaia\ DR3 results \cite{Gaia16aa,Gaia23aa}, specifically the \texttt{tbosb2} table\footnote{\texttt{https://vizier.cds.unistra.fr/viz-bin/VizieR?-source=I/357}}. Whilst the radial velocities on which these are based are not publicly available, and some of the results from \texttt{tbosb2} have proved unreliable \cite{Bashi+22mn,Tokovinin23aj,Merle+26mn}, this does provide a preliminary orbit from which masses can be inferred. The measured velocity amplitudes are $K_{\rm A} = 69.8 \pm 0.2$\kms\ and $K_{\rm B} = 83.4 \pm 0.2$\kms, and the systemic velocity is $25.42 \pm 0.08$\kms, based on 19 radial velocity measurements for each star. The imminent publication of \gaia\ DR4 will improve this situation by making available a set of medium-resolution spectra for this object from the \gaia\ RVS instrument \cite{Cropper+18aa}.

\section*{V681 Carinae}

V681~Car was identified as an EB using data from the third version of the All Sky Automated Survey (ASAS-3) \cite{Pojmanski97aca,Pojmanski02aca,Pojmanski03aca}. Pigulski \& Michalska \cite{PigulskiMichalska07aca} found $\delta$~Scuti pulsations, and measured an orbital period of 1.2219619(7)~d and a pulsation period of 0.2142292(6)~d. Its pulsations have since been considered in several works \cite{Liakos+12mn,Zhang++13apj,LiakosNiarchos17mn}, and it has been included in the TESS EB catalogue \cite{Prsa+22apjs} and the \gaia\ EB catalogue \cite{Mowlavi+23aa}. The pulsations were independently identified by Ula\c{s}, Szklen\'ar \& Szab\'o \cite{Ulas++25aa}. No further study of this object is available, and there is no spectroscopic orbit from \gaia\ DR3.


\section*{Photometric observations}


\begin{table}[t]
\caption{\itshape TESS observations of V575~Car. The entries in the table show what 
reduction pipeline(s) produced available data for each sector and observing cadence. 
The data used in the current work are given in bold font. \label{tab:v575sec}}
\centering
\begin{tabular}{lllll}
Sector & 1800\,s        & 600\,s         & 200\,s         & 120\,s     \\[3pt]
7      & TESS-SPOC, QLP & --             & --             & {\bf SPOC} \\
8      & TESS-SPOC, QLP & --             & --             & {\bf SPOC} \\
9      & TESS-SPOC, QLP & --             & --             & {\bf SPOC} \\
33     & --             & TESS-SPOC, QLP & --             & {\bf SPOC} \\
34     & --             & TESS-SPOC, QLP & --             & {\bf SPOC} \\
35     & --             & TESS-SPOC, QLP & --             & {\bf SPOC} \\
61     & --             & --             & TESS-SPOC, QLP & {\bf SPOC} \\
62     & --             & --             & TESS-SPOC, QLP & {\bf SPOC} \\
87     & --             & --             & {\bf QLP}      & --         \\
88     & --             & --             & {\bf QLP}      & --         \\
89     & --             & --             & {\bf QLP}      & --         \\
\end{tabular}
\end{table}

\begin{table}[tbhp]
\caption{\itshape TESS observations of V681~Car. See Table~\ref{tab:v575sec} for details \label{tab:v681sec}}
\centering
\begin{tabular}{lllll}
Sector & 1800\,s        & 600\,s         & 200\,s         & 120\,s     \\[3pt]
1      & QLP            & --             & --             & --         \\
3      &                & --             & --             & --         \\
4      & TESS-SPOC, QLP & --             & --             & {\bf SPOC} \\
6      & TESS-SPOC, QLP & --             & --             & {\bf SPOC} \\
7      & TESS-SPOC, QLP & --             & --             & {\bf SPOC} \\
8      & TESS-SPOC, QLP & --             & --             & {\bf SPOC} \\
9      & TESS-SPOC, QLP & --             & --             & {\bf SPOC} \\
10     & TESS-SPOC, QLP & --             & --             & {\bf SPOC} \\
11     & TESS-SPOC, QLP & --             & --             & {\bf SPOC} \\
13     & TESS-SPOC, QLP & --             & --             & {\bf SPOC} \\
27     & --             & {\bf QLP}      & --             & --         \\
28     & --             & {\bf QLP}      & --             & --         \\
30     & --             & {\bf QLP}      & --             & --         \\
31     & --             & {\bf QLP}      & --             & --         \\
33     & --             & {\bf QLP}      & --             & --         \\
34     & --             & {\bf QLP}      & --             & --         \\
35     & --             & {\bf QLP}      & --             & --         \\
36     & --             & {\bf QLP}      & --             & --         \\
37     & --             & {\bf QLP}      & --             & --         \\
38     & --             & {\bf QLP}      & --             & --         \\
61     & TESS-SPOC, QLP & --             & --             & {\bf SPOC} \\
62     & TESS-SPOC, QLP & --             & --             & {\bf SPOC} \\
63     & TESS-SPOC, QLP & --             & --             & {\bf SPOC} \\
64     & TESS-SPOC, QLP & --             & --             & {\bf SPOC} \\
67     & TESS-SPOC, QLP & --             & --             & {\bf SPOC} \\
68     & TESS-SPOC, QLP & --             & --             & {\bf SPOC} \\
69     & TESS-SPOC, QLP & --             & --             & {\bf SPOC} \\
87     & --             & --             & QLP            & {\bf SPOC} \\
88     & --             & --             & QLP            & {\bf SPOC} \\
90     & --             & --             & QLP            & {\bf SPOC} \\
94     & --             & --             & QLP            & {\bf SPOC} \\
95     & --             & --             & QLP            & {\bf SPOC} \\
96     & --             & --             & QLP            & {\bf SPOC} \\
97     & --             & --             & {\bf QLP}      & --         \\
\end{tabular}
\end{table}

Both targets have been observed by the Transiting Exoplanet Survey Satellite (TESS \cite{Ricker+15jatis}) mission. V575~Car was observed in 11 sectors, including three sets of three consecutive sectors. V681~Car is adjacent to the southern continuous-viewing zone for this mission and has been observed in 34 sectors consisting of four groups of mostly-contiguous sectors.

TESS has now observed 106 sectors, and the profusion of observing cadences and data reduction pipelines makes it difficult to describe neatly in prose. We have therefore summarised this information in Tables \ref{tab:v575sec} and \ref{tab:v681sec}. In all cases the original exposure time is 2~s but images are stacked on board the spacecraft to cadences which are multiples of this, to decrease the amount of data requiring transmission to Earth. The SPOC data come from a reduction pipeline run by the TESS Science Processing Center (SPOC \cite{Jenkins+16spie}) on those targets pre-selected for short-cadence data (having cadences of 120~s and sometimes 20~s). The TESS-SPOC pipeline is the same except applied to the full-frame images, which had a cadence of 1800~s for the primary mission (first two years), 600~s for the first extended mission (approximately years 3 and 4), and 200~s subsequently. The \textsc{Quick Look Pipeline} (QLP \cite{Huang+20rnaas}) also produces light-curves from the full-frame images, for every star brighter than TESS magnitude $T=13.5$. Other pipelines exist but the data from them were not considered in the current work.

In all cases we used the shortest cadence available to ensure the best available temporal resolution. We did not use QLP data in our analysis of eclipses because our experience is that the eclipses are usually too deep in those light-curves \cite{Me26obs3,Me26obs4}. V681~Car was observed in TESS sector 3 but reduced data are not available from any of the three pipelines considered in the current work.

\begin{figure}[t] \centering \includegraphics[width=\textwidth]{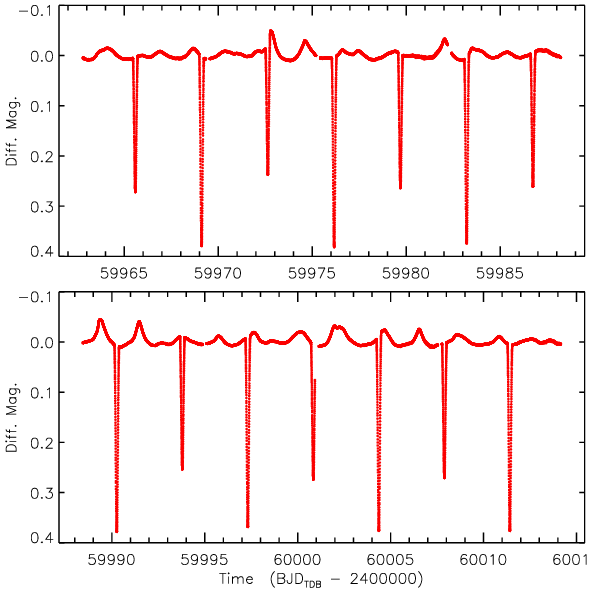} \\
\caption{\label{fig:time575} Light-curves of V575~Car from TESS sectors 61 (top) and 62
(bottom). Other sectors are similar so are not shown.} \end{figure}

\begin{figure}[t] \centering \includegraphics[width=\textwidth]{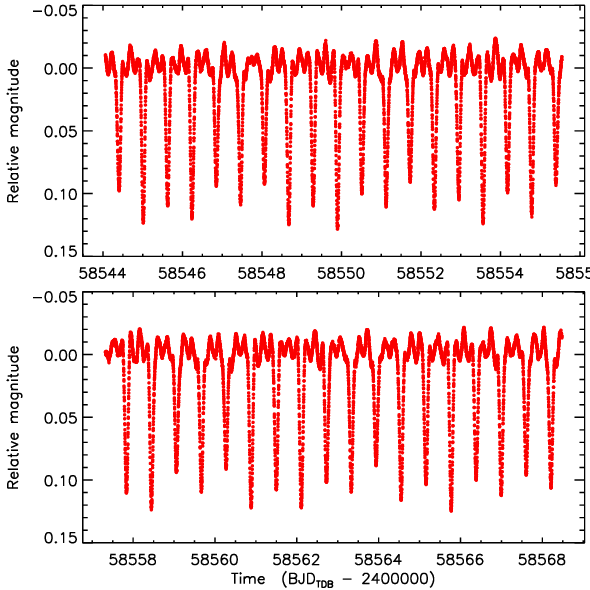} \\
\caption{\label{fig:time681} Light-curves of V681~Car from TESS sector 9 (both panels).
Other sectors are similar so are not shown.} \end{figure}

We downloaded the data from the Mikulski Archive for Space Telescopes (MAST\footnote{\texttt{https://mast.stsci.edu/portal/Mashup/Clients/Mast/Portal.html}}) using the {\sc lightkurve} package \cite{Lightkurve18}. The ``hard'' quality flag was specified to reject data of lower quality. The light-curves were then converted to magnitudes, and the median magnitude was subtracted for each sector. Representative sectors of the light-curves are shown in Figs.\ \ref{fig:time575} and \ref{fig:time681}.

\section*{Light-curve analysis}

We modelled the TESS data, treating the light-curves from each sector either separately or together. We used version 45 of the {\sc jktebop}\footnote{\texttt{http://www.astro.keele.ac.uk/jkt/codes/jktebop.html}} code \cite{Me++04mn2,Me13aa} and included as fitted parameters: the orbital period ($P$); a reference time of primary minimum ($T_0$); the sum and ratio of the fractional radii ($r_{\rm A}+r_{\rm B}$ and $k = r_{\rm B}/r_{\rm A}$); the central surface brightness ratio ($J$); third light ($L_3$), and orbital inclination ($i$). We included polynomials of brightness versus time for each unbroken stretch of data to normalise the light-curves to zero magnitude. Limb darkening (LD) was incorporated using the power-2 law \cite{Hestroffer97aa,Maxted18aa,Me23obs2} and the LD coefficients were initialised to values from theoretical predictions \cite{ClaretSouthworth22aa,ClaretSouthworth23aa}.

\begin{figure}[t] \centering \includegraphics[width=\textwidth]{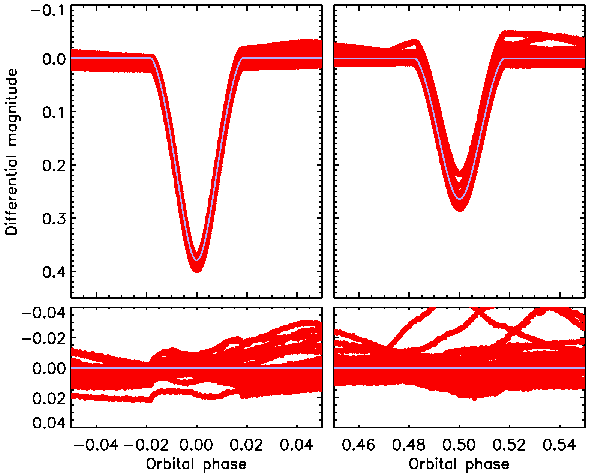} \\
\caption{\label{fig:phase575} {\sc jktebop} best fit to the full SPOC light-curve of V575~Car.
The primary eclipse is shown in the left panels, and the secondary eclipse in the right panels. 
The light-curves are shown in the upper panels and the residuals of the fit in the lower panels. 
The data are shown as filled red circles and the best fit is shown using a light blue solid line.} 
\end{figure}

For V575~Car we based our analysis on a joint fit of all SPOC data (sectors 7, 8, 9, 33, 34, 35, 61 and 62) with the reasoning that we should include as many eclipses as possible to mitigate against biases caused by the pulsations, but not include QLP data due to the possibility of apparent changes in eclipse depth. Initial exploratory fits showed that the orbit has a small but non-zero eccentricity, which we parameterised as $e\cos\omega$ and $e\sin\omega$ where $e$ is the orbital eccentricity and $\omega$ is the argument of periastron. Neglecting eccentricity results in the best-fitting ratio of the radii exceeding unity, in conflict with the normal behaviour of main-sequence stars. We had to fix all four LD coefficients at theoretical values to avoid unphysical results. The parameters of this fit are reported in Table~\ref{tab:jktebop}.

The large amplitude of the pulsations makes error analysis challenging for V575~Car. We chose to us the residual-permutation method for this \cite{Me08mn} as it conservatively accounts for the deformation of eclipses by treating the pulsations as correlated noise. This method was run on the full SPOC light-curve in order to average out the effects of the pulsations by simultaneously fitting a large number of eclipses. The uncertainties from this approach are given in Table~\ref{tab:jktebop}. The fractional radii are quite uncertain (2.3\% for $r_{\rm A}$ and 6.4\% for $r_{\rm B}$) and this could be improved by obtaining further data, modelling the pulsations rather than treating them as correlated noise, and/or applying a spectroscopic light ratio to constrain the model. We leave this for future work.

\begin{figure}[t] \centering \includegraphics[width=\textwidth]{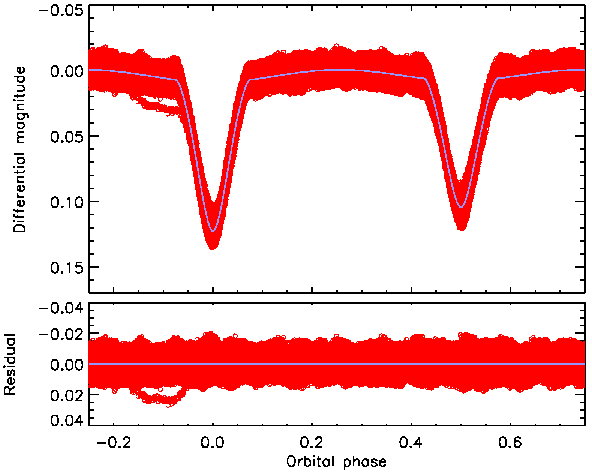} \\
\caption{\label{fig:phase681} {\sc jktebop} best fit to the full SPOC light-curve of V681~Car 
(upper panel) and the residuals of the fit (lower panel). The data are shown as filled red 
circles. The best fit is shown using a light blue solid line.} \end{figure}

For V681~Car we obtained a fit to all SPOC data (see Table~\ref{tab:v681sec}) as these have the best temporal resolution. We found no evidence of orbital eccentricity so assumed a circular orbit, as expected for such a short-period system. The shallow eclipses require a large third light for a good fit, and we were able to fit for one LD coefficient per star. The fitted parameters can be found in Table~\ref{tab:jktebop}.

The much larger number of eclipses observed for V681~Car, compared to V575~Car, allowed us to obtain error bars by the data-subdivision method instead of the much more computationally-intensive residual-permutation simulations. To do this we fitted each sector individually and took the standard error of each set of parameter values as its uncertainty (Table~\ref{tab:jktebop}). The ratio of the radii for this system is very uncertain, so the individual fractional radii are not precisely measured. This is due to the eclipses being partial, the pulsations adding to the noise level of the data, and the large amount of third light.

A feature reminiscent of a planetary transit is visible in the fit and residuals around phase 0.9 ($=-0.1$) in Fig.~\ref{fig:phase681}, which would be scientifically interesting if confirmed. However, inspection of the fit as a function of time shows that it is an artefact arising from a combination of the pulsations and some instrumental trends not fully removed by the nomalisation polynomials.

\begin{table} \centering
\caption{\em \label{tab:jktebop} Photometric parameters of both targets measured using 
{\sc jktebop} from the TESS light-curves. All error bars in the current work are 1$\sigma$.}
\begin{tabular}{l r@{\,$\pm$\,}l r@{\,$\pm$\,}l}
{\em Parameter}                           & \multicolumn{2}{c}{\em V575~Car}   & \multicolumn{2}{c}{\em V681~Car} \\[3pt]
{\it Fitted parameters:} \\                                                    
Orbital inclination (\degr)               &      87.74     &  0.22             &    83.50       &  0.11             \\
Sum of the fractional radii               &       0.1201   &  0.0015           &     0.4645     &  0.0026           \\
Ratio of the radii                        &       0.706    &  0.063            &     0.92       &  0.11             \\
$e\cos\omega$                             &    $-$0.000014 &  0.000064         & \multicolumn{2}{c}{0.0 (fixed)}    \\
$e\sin\omega$                             &    $-$0.0167   &  0.0087           & \multicolumn{2}{c}{0.0 (fixed)}    \\
Central surface brightness ratio          &       0.7314   &  0.0067           &     0.859      &  0.027            \\
Third light                               &       0.030    &  0.016            &     0.72       &  0.15             \\
LD coefficient $c$ of star~A              & \multicolumn{2}{c}{0.6505 (fixed)} &     0.68       &  0.12             \\
LD coefficient $c$ of star~B              & \multicolumn{2}{c}{0.6581 (fixed)} &     0.75       &  0.16             \\
LD coefficient $\alpha$ of star~A         & \multicolumn{2}{c}{0.4672 (fixed)} & \multicolumn{2}{c}{0.4679 (fixed)} \\
LD coefficient $\alpha$ of star~B         & \multicolumn{2}{c}{0.5149 (fixed)} & \multicolumn{2}{c}{0.4250 (fixed)} \\
{\it Derived parameters:} \\
Fractional radius of star~A               &       0.0704   &   0.0016          &     0.243      &  0.013            \\
Fractional radius of star~B               &       0.0497   &   0.0032          &     0.222      &  0.014            \\ 
Light ratio $\ell_{\rm B}/\ell_{\rm A}$   &       0.360    &   0.070           &     0.71       &  0.19             \\
Orbital eccentricity                      &       0.0167   &   0.0087          & \multicolumn{2}{c}{0.0 (fixed)}    \\
Argument of periastron ($^\circ$)         &     269.94     &   0.31            & \multicolumn{2}{c}{           }    \\
\end{tabular}
\end{table}


\section*{Orbital ephemerides}

\begin{table} \centering
\caption{\em Times of mid-eclipse for V575~Car and their residuals versus the linear ephemeris. \label{tab:tmin575}}
\setlength{\tabcolsep}{10pt}
\begin{tabular}{rrrrr}
{\em Orbital} & {\em Eclipse time}  & {\em Uncertainty} & {\em Residual} & {\em TESS}   \\
{\em cycle}   & {\em (BJD$_{TDB}$)} & {\em (d)}         & {\em (d)}      & {\em sector} \\[3pt]
$-105.0$ & 2458502.583149 & 0.000214 & $-0.000110$ &  7 \\   
$-102.0$ & 2458523.735297 & 0.000342 & $ 0.000207$ &  8 \\   
$ -98.0$ & 2458551.937456 & 0.000214 & $-0.000075$ &  9 \\   
$  -5.0$ & 2459207.644868 & 0.000397 & $ 0.000584$ & 33 \\   
$   0.0$ & 2459242.897446 & 0.000212 & $ 0.000110$ & 34 \\   
$   3.0$ & 2459264.049315 & 0.000333 & $ 0.000149$ & 35 \\   
$ 104.0$ & 2459976.160272 & 0.000225 & $-0.000530$ & 61 \\   
$ 108.0$ & 2460004.363379 & 0.000243 & $ 0.000136$ & 62 \\   
$ 203.0$ & 2460674.171081 & 0.000212 & $-0.000136$ & 87 \\   
$ 207.0$ & 2460702.373879 & 0.000216 & $ 0.000221$ & 88 \\   
$ 211.0$ & 2460730.576180 & 0.000257 & $ 0.000081$ & 89 \\   
\end{tabular}
\end{table}


We have calculated ephemerides for both targets based only on the TESS data, to help with future studies of these objects. We obtained a {\sc jktebop} fit for every TESS sector for which a light-curve was available, including {\sc qlp} as well as {\sc spoc} data reduction types (see Tables \ref{tab:v575sec} and \ref{tab:v681sec}). The times of eclipse are given in Tables \ref{tab:tmin575} and Tables \ref{tab:tmin681}. 

For V575~Car we found the formal error bars to be underestimates of the true uncertainties, for which we blame the pulsations, so the error bars on the times of minimum and the calculated ephemeris were scaled to give a reduced $\chi^2$ of unity. We fitted a straight line versus epoch to obtain this ephemeris:
\begin{equation}
\mbox{Min~I} = {\rm BJD}_{\rm TDB}~ 2459242.89734 (9) + 7.0506103 (7) E
\end{equation}
where a bracketed number represents the uncertainty in the final digit of the preceding quantity. A linear ephemeris (constant orbital period) is an acceptable fit to the times of minimum, and the rms scatter of the timings is 23.4~s.

\begin{table} \centering
\caption{\em Times of mid-eclipse for V681~Car and their residuals versus the linear ephemeris. \label{tab:tmin681}}
\setlength{\tabcolsep}{10pt}
\begin{tabular}{rrrrr}
{\em Orbital} & {\em Eclipse time}  & {\em Uncertainty} & {\em Residual} & {\em TESS}   \\
{\em cycle}   & {\em (BJD$_{TDB}$)} & {\em (d)}         & {\em (d)}      & {\em sector} \\[3pt]
$  -68.0$ & 2458479.083301 & 0.000182 & $-0.000018$ &  6 \\
$  -49.0$ & 2458502.281712 & 0.000174 & $ 0.000144$ &  7 \\
$  -28.0$ & 2458527.921345 & 0.000200 & $-0.000393$ &  8 \\
$   -6.0$ & 2458554.783045 & 0.000174 & $ 0.000177$ &  9 \\
$   16.0$ & 2458581.643640 & 0.000171 & $-0.000359$ & 10 \\
$   38.0$ & 2458608.505174 & 0.000178 & $ 0.000045$ & 11 \\
$   86.0$ & 2458667.111201 & 0.000152 & $-0.000030$ & 13 \\
$  397.0$ & 2459046.829996 & 0.000334 & $ 0.000059$ & 27 \\
$  418.0$ & 2459072.470347 & 0.000345 & $ 0.000240$ & 28 \\
$  466.0$ & 2459131.076293 & 0.000362 & $ 0.000084$ & 30 \\
$  486.0$ & 2459155.495369 & 0.000336 & $-0.000050$ & 31 \\
$  533.0$ & 2459212.880551 & 0.000334 & $-0.000010$ & 33 \\
$  555.0$ & 2459239.741671 & 0.000336 & $-0.000020$ & 34 \\
$  576.0$ & 2459265.381892 & 0.000433 & $ 0.000031$ & 35 \\
$  601.0$ & 2459295.906065 & 0.000402 & $ 0.000193$ & 36 \\
$  619.0$ & 2459317.883200 & 0.000365 & $ 0.000039$ & 37 \\
$  645.0$ & 2459349.628236 & 0.000351 & $ 0.000103$ & 38 \\
$ 1157.0$ & 2459974.760210 & 0.000158 & $ 0.000317$ & 61 \\
$ 1178.0$ & 2460000.400002 & 0.000163 & $-0.000060$ & 62 \\
$ 1200.0$ & 2460027.261362 & 0.000141 & $ 0.000169$ & 63 \\
$ 1222.0$ & 2460054.122165 & 0.000143 & $-0.000158$ & 64 \\
$ 1293.0$ & 2460140.810663 & 0.000149 & $ 0.000147$ & 67 \\
$ 1316.0$ & 2460168.892838 & 0.000156 & $ 0.000231$ & 68 \\
$ 1338.0$ & 2460195.753616 & 0.000152 & $-0.000121$ & 69 \\
$ 1731.0$ & 2460675.591185 & 0.000136 & $-0.000016$ & 87 \\
$ 1755.0$ & 2460704.894302 & 0.000119 & $ 0.000050$ & 88 \\
$ 1801.0$ & 2460761.058395 & 0.000121 & $-0.000039$ & 90 \\
$ 1891.0$ & 2460870.944746 & 0.000143 & $-0.000130$ & 94 \\
$ 1912.0$ & 2460896.585155 & 0.000138 & $ 0.000109$ & 95 \\
$ 1931.0$ & 2460919.782954 & 0.000134 & $-0.000341$ & 96 \\
$ 1964.0$ & 2460960.075114 & 0.000165 & $ 0.000124$ & 97 \\
\end{tabular}
\end{table}


The situation for V681~Car is very similar: the error bars underestimate the true uncertainties so were rescaled, and the linear ephemeris is preferred because more complex ephemerides do not provide a significantly better fit. Our fitted linear ephemeris is 
\begin{equation}
\mbox{Min~I} = {\rm BJD}_{\rm TDB}~ 2458562.10863 (6) + 1.22096047 (5) E
\end{equation}
and the rms scatter in the timings is 14.5~s.


\section*{Pulsation analysis}

We explored the pulsation properties of both targets by analysing the residuals of the {\sc jktebop} fits to sets of TESS sectors. Amplitude spectra were calculated using version 1.2.0 of the {\sc period04} code \cite{LenzBreger05coast}.

\begin{sidewaysfigure} \centering
\includegraphics[width=\textwidth]{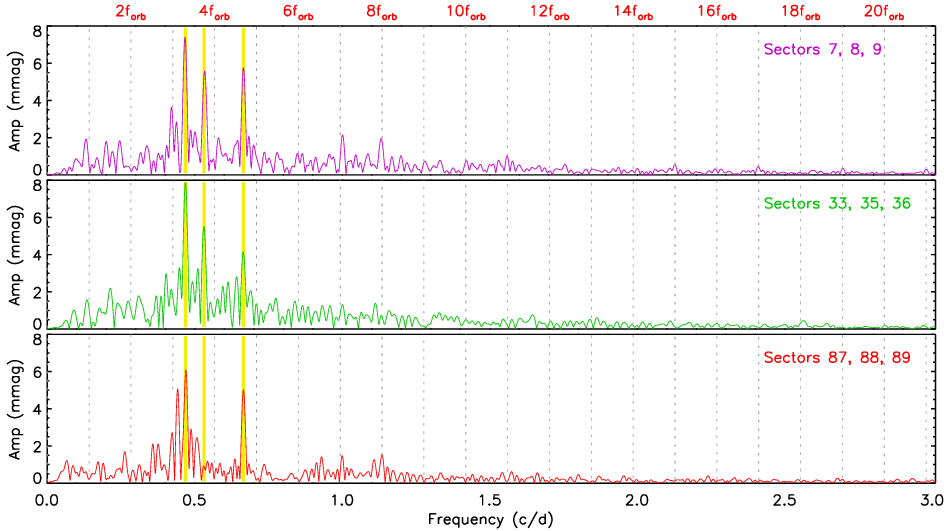}
\caption{\label{fig:freq575} Frequency spectra of V575~Car from the three sets of TESS 
sectors (labelled on each panel). The frequency spectra are plotted with coloured lines. 
Multiples of the orbital frequency are plotted with grey dashed lines and annotated at 
the top of the plot. The frequencies in Table~\ref{tab:freq575} are shown with thick 
light-yellow lines.} \end{sidewaysfigure}

For V575~Car we analysed three sets of consecutive sectors separately, to obtain good frequency resolution whilst avoiding aliasing patterns caused by long time intervals without observations. These sets of sectors were 7--9 ({\sc spoc} light-curves), 33--35 ({\sc spoc} light-curves) and 87--89 ({\sc qlp} light-curves). The amplitude spectra in Fig.~\ref{fig:freq575} show clear evidence for three periodicities in the region of 0.5\cd, but no pulsations at frequencies beyond this. We discounted several frequencies at submultiples of the orbital period because these are probably caused by imperfect fits to the eclipses due to the large amplitude of the pulsations. Table~\ref{tab:freq575} gives the frequencies and amplitudes measured from the data from sectors 7--9. The uncertainties in the frequencies come from the least-squares fit, whereas those for the amplitudes and phases are from Monte Carlo simulations. Frequency $f_2$ is not detected in the data from sectors 87--89, indicating either intrinsic changes to the star from which it originates or an instrumental or data-reduction effect.

%
%
%
 
\begin{table} \centering
\caption{\em Significant pulsation frequencies found in the TESS sectors 7--9 
light-curve of V575~Car after subtraction of the effects of binarity. \label{tab:freq575}}
\setlength{\tabcolsep}{12pt}
\begin{tabular}{lccc}
{\em Label} & {\em Frequency (d$^{-1}$)} & {\em Amplitude (mmag)} & {\em Phase} \\[3pt]
$f_{1}$ & $0.46793 \pm 0.00004$ & $7.03 \pm 0.04$ & $0.4146 \pm 0.0010$ \\
$f_{2}$ & $0.53183 \pm 0.00006$ & $4.77 \pm 0.04$ & $0.5073 \pm 0.0013$ \\
$f_{3}$ & $0.66482 \pm 0.00005$ & $5.42 \pm 0.04$ & $0.7006 \pm 0.0012$ \\
\end{tabular}
\end{table}

For V681~Car we analysed sectors 6--11, 61--69 and 87--96, and present results for the first of these because it is the only group containing no gaps due to missing sectors. We did not perform an exhaustive ``peak-bagging'' exercise, but instead chose 14 of the strongest frequencies which were present in all three amplitude spectra to give a flavour of the properties of the pulsations. The measured properties are given in Table~\ref{tab:freq681}, with uncertainties calculated in the same way as those for V575~Car.

\begin{sidewaysfigure} \centering
\includegraphics[width=\textwidth]{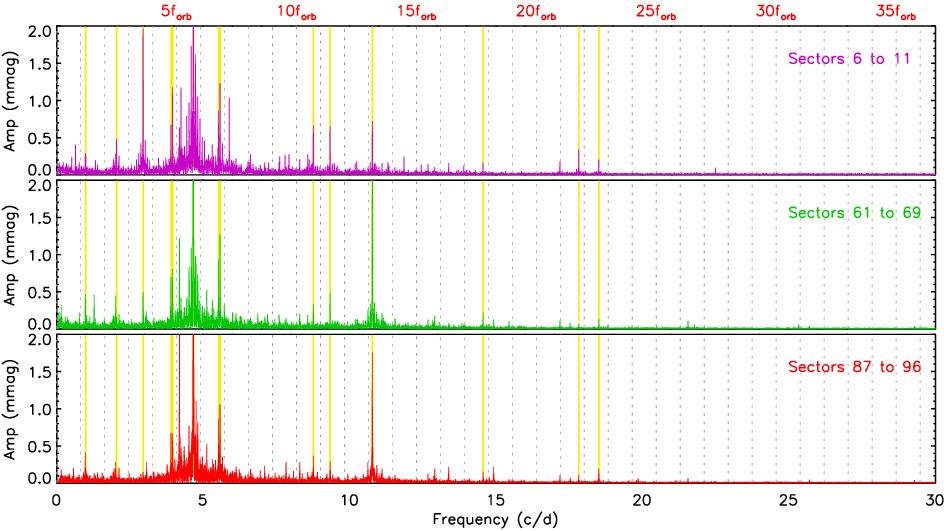}
\caption{\label{fig:freq681} Frequency spectra of V681~Car from the three sets of TESS 
sectors (labelled on each panel). The frequency spectra are plotted with coloured lines. 
Multiples of the orbital frequency are plotted with grey dashed lines and annotated at 
the top of the plot. The frequencies in Table~\ref{tab:freq681} are shown with thick 
light-yellow lines.} \end{sidewaysfigure}

\begin{table} \centering
\caption{\em Significant pulsation frequencies found in the TESS sectors 6--11 
light-curve of V681~Car after subtraction of the effects of binarity. \label{tab:freq681}}
\setlength{\tabcolsep}{12pt}
\begin{tabular}{lccc}
{\em Label} & {\em Frequency (d$^{-1}$)} & {\em Amplitude (mmag)} & {\em Phase} \\[3pt]
$f_{1}$  & $ 0.98540 \pm 0.00032$ & $0.29111 \pm 0.00012$ & $0.8488 \pm 0.0145$ \\
$f_{2}$  & $ 2.04495 \pm 0.00007$ & $0.50117 \pm 0.00011$ & $0.2204 \pm 0.0034$ \\
$f_{3}$  & $ 2.95073 \pm 0.00002$ & $2.00270 \pm 0.00010$ & $0.8507 \pm 0.0008$ \\
$f_{4}$  & $ 3.90487 \pm 0.00006$ & $0.60907 \pm 0.00012$ & $0.1796 \pm 0.0029$ \\
$f_{5}$  & $ 3.95741 \pm 0.00003$ & $1.11252 \pm 0.00011$ & $0.8487 \pm 0.0019$ \\
$f_{6}$  & $ 4.66818 \pm 0.00004$ & $8.24466 \pm 0.00012$ & $0.5924 \pm 0.0002$ \\
$f_{7}$  & $ 5.52948 \pm 0.00004$ & $0.80328 \pm 0.00013$ & $0.5889 \pm 0.0024$ \\
$f_{8}$  & $ 5.57945 \pm 0.00003$ & $1.33896 \pm 0.00012$ & $0.5081 \pm 0.0014$ \\
$f_{9}$  & $ 8.76614 \pm 0.00004$ & $0.66675 \pm 0.00015$ & $0.9527 \pm 0.0027$ \\
$f_{10}$ & $ 9.33666 \pm 0.00005$ & $0.64787 \pm 0.00011$ & $0.6912 \pm 0.0032$ \\
$f_{11}$ & $10.78111 \pm 0.00005$ & $0.72642 \pm 0.00011$ & $0.4055 \pm 0.0024$ \\
$f_{12}$ & $14.56155 \pm 0.00021$ & $0.17172 \pm 0.00013$ & $0.3352 \pm 0.0106$ \\
$f_{13}$ & $17.82851 \pm 0.00022$ & $0.33979 \pm 0.00014$ & $0.0827 \pm 0.0074$ \\
$f_{14}$ & $18.51322 \pm 0.00017$ & $0.20421 \pm 0.00011$ & $0.9559 \pm 0.0092$ \\
\end{tabular}
\end{table}

\section*{The nature of V575~Car}

V575~Car is a DEB containing two similar F-stars, one or both of which shows pulsations that are obvious in the TESS light-curve. We extracted three pulsation frequencies in the region of 0.5\cd, two of which are clearly present in three light-curves obtained several years apart. We identify them as $\gamma$~Dor pulsations based on the properties of the system, and the pulsation profiles and frequencies. 

We have calculated preliminary physical properties for the system based on our photometric results (Table~\ref{tab:jktebop}) and the spectroscopic orbit from \gaia\ DR3. We find masses of $1.43 \pm 0.02$\Msun\ and $1.20 \pm 0.02$\Msun, and radii of $1.50 \pm 0.03$\Rsun\ and $1.06 \pm 0.07$\Rsun. Using the effective temperature of the system from the TESS Input Catalog \cite{Stassun+19aj} and the equations from our study of V454~Aur \cite{Me24obs3} we estimate temperatures for the two stars of $\TeffA = 7030 \pm 130$~K and $\TeffB = 6500 \pm 120$~K. These properties are a reasonable match to theoretical predictions from the {\sc parsec} stellar evolutionary models \cite{Bressan+12mn} for a solar metallicity and an age of roughly 1~Gyr. The temperatures correspond to spectral types of approximately F1 and F5, using the calibration from Pecaut \& Mamajek \cite{PecautMamajek13apjs}. 

V575~Car is scheduled to be observed using the PLATO satellite for two years beginning in mid-2027, possibly extended to four years depending on the strategy adopted for the mission. The expected photometric precision and frequency resolution greatly exceed those for the data currently available. An improved spectroscopic orbit can also be expected from the forthcoming \gaia\ DR4 release. V575~Car is an extremely promising system for future work.


\section*{The nature of V681~Car}

V681~Car is an earlier-type DEB than V575~Car and shows higher-frequency pulsations characteristic of the $\delta$~Scuti class. Its other distinguishing feature is the large amount of third light: star~A produces 16\% of the light of the system, star~B 12\%, and a third component 72\%. The RUWE (renormalised unit weight error) for the \gaia\ DR3 astrometric observations is 22.66; for context a good fit should give a RUWE of approximately unity and values above 1.3--1.4 indicate a poor fit \cite{Castroginard+24aa,Penoyre++22mn}. From this we conclude that the DR3 parallax is unreliable so cannot be used to obtain the distance to the system, and that a single-star astrometric solution is not a good fit to the \gaia\ astrometric measurements. 

Sharma et al.\ \cite{Sharma+18mn} determined the properties of the system from a high-resolution spectrum obtained with the HERMES spectrograph on the Anglo-Australian Telescope combined with the {\sc parsec} theoretical models: $\Teff = 7300 \pm 50$~K, a rather low metallicity of $\FeH = -0.54 \pm 0.05$, a surface gravity of $\logg = 4.11 \pm 0.11$, a mass of $M = 1.30 \pm 0.07$\Msun\ and a radius of $R = 1.62 \pm 0.26$. We have verified that these properties match the {\sc parsec} model predictions for a metal abundance of $Z=0.004$ and an age of 2.2~Gyr.

We can make simple inferences of the physical properties of the component stars by assuming that the properties found by Sharma et al.\ refer to the bright third component, that they are not significantly affected by the multiplicity of the system, and that the light fractions in the TESS passband are representative of the luminosities of the component stars. The luminosity from the \Teff\ and radius given above is approximately 7\Lsun, and the luminosities of the eclipsing stars are thus roughly 1.6\Lsun\ and 1.2\Lsun. These correspond to masses of 1.0\Msun\ and 0.95\Msun, and radii of 1.0\Rsun\ and 0.92\Rsun, in the {\sc parsec} isochrone used above. This ratio of the radii is a good match to that found from the light-curve (Table~\ref{tab:jktebop}). More sophisticated estimates of these properties could be obtained from the available data, but are not needed for the conclusions below.

The physical properties proposed in the previous paragraph are quite sensitive to the metallicity, which was obtained from a spectrum without accounting for the multiplicity of the system. If we discount this \FeH\ and default to a solar metallicity ($Z=0.017$ for the {\sc parsec} 1.2 models), an age of roughly 1.2~Gyr reproduces the \Teff\ and \logg\ found by ref.~\citenum{Sharma+18mn}. The masses of the stars then become 1.55, 1.15 and 1.05\Msun. This illustrates the dependence of the inferred system properties on the spectroscopic measurements.

Based on the properties found for the component stars of V681~Car, the spectral classification given in Table~\ref{tab:info} is too early and has the wrong luminosity class; it is probably affected by the multiplicity of the system. A classification of F0~V + F6~V + F8~V is a better match to the properties of the stars, based on the temperature scale from Pecaut \& Mamajek \cite{PecautMamajek13apjs}. We remind the reader that this is not a true spectroscopic classification, just a convenient indication of temperature and evolutionary state.

We also find that the pulsating star is very likely to be the bright third component, as the properties of the other two components are inconsistent with membership in the $\delta$~Scuti class of pulsators \cite{Murphy+19mn}. The light-curve in Fig.~\ref{fig:phase681} is consistent with this because it shows no significant change in pulsation amplitude during the eclipses. V681~Car is not a good candidate for further study because the eclipsing stars are not pulsating, their low light contributions and partial eclipses make it hard to measure the radii precisely, and it will be difficult to obtain spectroscopic radial velocity measurements for mass determination.


\section*{Summary}

We have presented a first analysis of the TESS light-curves of two DEBs containing pulsating stars. Both have been selected as targets for the full first two years of observations by the PLATO satellite.

V575~Car contains an early-F and a mid-F star with a slightly eccentric orbit of period 7.05~d. Its TESS light-curve shows $\gamma$~Dor pulsations at three frequencies, arising from one or both stars. Analysis of the TESS data combined with a spectroscopic orbit from \gaia\ DR3 yields the first measurements of the masses and radii of the component stars. V575~Car is a very promising candidate for further study once the PLATO data are available.

V681~Car shows eclipses on a 1.22~d period and $\delta$~Scuti pulsations. The shallowness of the eclipses requires the majority of the light of the system to come from a third component, and the poor \gaia\ DR3 astrometric solution suggests it is marginally spatially resolved. We used a published spectroscopic measurement of the properties of the third star and theoretical models to estimate the masses and radii of the eclipsing components to be similar to the Sun. The pulsations almost certainly arise from the third body, so V681~Car is not a promising candidate for further study.


\section*{Acknowledgements}
 
We thank Dr.\ Pierre Maxted for useful comments.
We acknowledge support from STFC under grant number ST/Y002563/1.

This paper includes data collected with the TESS mission, obtained from the MAST data archive at the Space Telescope Science Institute (STScI). Funding for US Institutions for the TESS mission is provided by the NASA Explorer Program. STScI is operated by the Association of Universities for Research in Astronomy, Inc., under NASA contract NAS 5–26555.


This work has made use of data from the European Space Agency (ESA) mission {\it Gaia}\footnote{\texttt{https://www.cosmos.esa.int/gaia}}, processed by the {\it Gaia} Data Processing and Analysis Consortium (DPAC\footnote{\texttt{https://www.cosmos.esa.int/web/gaia/dpac/consortium}}). Funding for the DPAC has been provided by national institutions, in particular the institutions participating in the {\it Gaia} Multilateral Agreement.

The following resources were used in the course of this work: the NASA Astrophysics Data System; the SIMBAD database operated at CDS, Strasbourg, France; and the ar$\chi$iv scientific paper preprint service.

Microsoft Copilot was used as a search tool during this work. Artificial Intelligence (AI) was not used to generate or modify any text in this paper.

For the purposes of open access, the authors have applied a Creative Commons Attribution (CC BY-NC-SA) licence to any Accepted Author Manuscript version arising from this submission.



\end{document}